\documentclass[letterpaper,10pt]{article} 

\usepackage{opticameet3} %

\newcommand\authormark[1]{\textsuperscript{#1}}

\usepackage{amsmath}

\usepackage{amssymb}
\usepackage[colorlinks=true,bookmarks=false,citecolor=blue,urlcolor=blue]{hyperref} 
\usepackage[font={footnotesize}]{caption}
\usepackage{subcaption}

\usepackage[nohyperlinks,nolist]{acronym}
\usepackage{booktabs}
\usepackage{multirow}
\usepackage{pgfplots}
\usepgfplotslibrary{groupplots}  %
\pgfplotsset{compat=newest}
\usepackage{wrapfig}
\usepackage{caption}
\usepackage{bm}
\usetikzlibrary{positioning, arrows.meta, shapes.geometric}

\newlength{\ww}
\newlength{\pw}%
\newlength{\ph}%
\newlength{\hs}%
\newlength{\vs}%
\definecolor{KITbrown}{cmyk}{0.35, 0.5, 1, 0}

\definecolor{KITgreen}{rgb}{0,.59,.51}
\colorlet{kit-green100}{KITgreen!100}
\colorlet{kit-green70}{KITgreen!70}
\colorlet{kit-green50}{KITgreen!50}
\colorlet{kit-green30}{KITgreen!30}
\colorlet{kit-green15}{KITgreen!15}

\definecolor{KITpalegreen}{RGB}{130,190,60}
\colorlet{kit-palegreen100}{KITpalegreen}
\colorlet{kit-palegreen70}{KITpalegreen!70}
\colorlet{kit-palegreen50}{KITpalegreen!50}
\colorlet{kit-palegreen30}{KITpalegreen!30}
\colorlet{kit-palegreen15}{KITpalegreen!15}

\definecolor{KITblue}{rgb}{.27, .39, .66}
\colorlet{kit-blue100}{KITblue!100}
\colorlet{kit-blue70}{KITblue!70}
\colorlet{kit-blue50}{KITblue!50}
\colorlet{kit-blue30}{KITblue!30}
\colorlet{kit-blue15}{KITblue!15}
 
\definecolor{KITyellow}{rgb}{.98, .89, 0}
\colorlet{kit-yellow100}{KITyellow!100}
\colorlet{kit-yellow70}{KITyellow!70}
\colorlet{kit-yellow50}{KITyellow!50}
\colorlet{kit-yellow30}{KITyellow!30}
\colorlet{kit-yellow15}{KITyellow!15}
 
\definecolor{KITorange}{rgb}{.87, .60, .10}
\colorlet{kit-orange100}{KITorange!100}
\colorlet{kit-orange70}{KITorange!70}
\colorlet{kit-orange50}{KITorange!50}
\colorlet{kit-orange30}{KITorange!30}
\colorlet{kit-orange15}{KITorange!15}
 
\definecolor{KITred}{rgb}{.63, .13, .13}
\colorlet{kit-red100}{KITred!100}
\colorlet{kit-red70}{KITred!70}
\colorlet{kit-red50}{KITred!50}
\colorlet{kit-red30}{KITred!30}
\colorlet{kit-red15}{KITred!15}
 
\definecolor{KITpurple}{RGB}{160, 0, 120}
\colorlet{kit-purple100}{KITpurple}
\colorlet{kit-purple70}{KITpurple!70}
\colorlet{kit-purple50}{KITpurple!50}
\colorlet{kit-purple30}{KITpurple!30}
\colorlet{kit-purple15}{KITpurple!15}
 
\definecolor{KITcyanblue}{RGB}{80, 170, 230}
\colorlet{kit-cyanblue100}{KITcyanblue}
\colorlet{kit-cyanblue70}{KITcyanblue!70}
\colorlet{kit-cyanblue50}{KITcyanblue!50}
\colorlet{kit-cyanblue30}{KITcyanblue!30}
\colorlet{kit-cyanblue15}{KITcyanblue!15}

\acrodef{MLP}[MLP]{multi-layer perceptron}
\acrodef{KAN}[KAN]{Kolmogorov-Arnold network}
\acrodef{CNN}[CNN]{convolutional neural network}
\acrodef{ROP}[ROP]{received optical power}
\acrodef{sps}[sps]{samples per symbol}
\acrodef{MSE}[MSE]{mean squared error}
\acrodef{LR}[LR]{learning rate}
\acrodef{rvms}[rvms]{real-valued multiplications per symbol}
\acrodef{BER}[BER]{bit error rate}
\acrodef{IM/DD}[IM/DD]{intensity-modulation and direct-detection}
\acrodef{GRU}[GRU]{gated recurrent unit}
\acrodef{ANN}[ANN]{artificial neural network}
\acrodef{FIR}[FIR]{finite impulse response}
\acrodef{LUT}[LUT]{lookup table}
\acrodef{MSB}[MSB]{most significant bit}
\acrodef{QPSK}[QPSK]{quadrature phase-shift keying}
\acrodef{CD}[CD]{chromatic dispersion}
\acrodef{JDD}[JDD]{joint demodulation and decoding}
\acrodef{SDD}[SDD]{sequential demodulation and decoding}

\acrodef{DFB}[DFB]{distributed-feedback laser}
\acrodef{DSP}[DSP]{digital signal processing}
\acrodef{DP-QPSK}[DP-QPSK]{dual-polarization quadrature phase-shift keying}
\acrodef{PS-QPSK}[PS-QPSK]{polarization-switched QPSK}
\acrodef{EAM}[EAM]{electro-absorption modulator}
\acrodef{LLR}[LLR]{log-likelihood ratio}
\acrodef{LDPC}[LDPC]{low-density parity-check}
\acrodef{BP}[BP]{belief propagation}
\acrodef{FER}[FER]{frame error rate}
\acrodef{PCM}[PCM]{parity-check matrix}
\acrodef{AWGN}[AWGN]{additive white Gaussian noise}
\acrodef{SPA}[SPA]{sum-product algorithm}

\acrodef{FPGA}[FPGA]{field-programmable gate array}

\acrodef{SSFM}[SSFM]{standard single-mode fiber}
\acrodef{SOA}[SOA]{semiconductor optical amplifier}
\acrodef{SNR}[SNR]{signal-to-noise ratio}

\acrodef{NRZ}[NRZ]{non-return-to-zero}

\acrodef{ONU}[ONU]{optical network unit}
\acrodef{OLT}[OLT]{optical line terminal}
\acrodef{OOK}[OOK]{on-off-keying}

\acrodef{PAM4}[PAM4]{4-ary pulse amplitude modulation}
\acrodef{PON}[PON]{passive optical network}

\acrodef{VOA}[VOA]{variable optical attenuator}

\pgfplotsset{
    sdd13/.style={color=KITbrown,  thick, mark=+,        mark size=1.9pt},
    sdd/.style={  color=KITred,    thick, mark=square*,  mark size=1.7pt},
    sdd134/.style={color=KITorange,thick, mark=triangle, mark size=1.7pt},
    jdd10/.style={color=KITgreen,  thick, mark=o,        mark size=1.7pt},
    jdd50/.style={color=KITpurple, thick, mark=star,     mark size=1.7pt},
    jdd/.style={  color=KITblue,   thick, mark=*,        mark size=1.7pt}
}

\begin{document}
\usetikzlibrary{fit}
\title{One Receiver, Two Formats: Joint Demodulation and Decoding of PS-QPSK on DP-QPSK Hardware}

\author{Daniel Platz,\authormark{1} Rodrigo Fischer,\authormark{1,*} Jonathan Mandelbaum,\authormark{1}\\ Gabriele Di Rosa,\authormark{2} and Laurent Schmalen\authormark{1}}

\address{\authormark{1}Communications Engineering Lab (CEL), Karlsruhe Institute of Technology, 76131 Karlsruhe, Germany\\ \authormark{2}Adtran Networks SE, Fraunhoferstr. 9a, 82152 Martinsried/Munich, Germany\\
}
\email{\authormark{*}\texttt{rodrigo.fischer@kit.edu}} %
\begin{abstract}
We exploit the \acs{PS-QPSK} parity constraint in joint demodulation and decoding to reuse \acs{DP-QPSK} receiver hardware. Simulations show a 0.23~dB gain over a dedicated \acs{PS-QPSK} demodulator, confirmed with an experimental coherent-\acs{PON} setup.
\end{abstract}
\vspace{0pt}
\section{Introduction}

\acresetall
In coherent optical systems that target low-complexity implementation and large power budgets, \acf{DP-QPSK} is often the default modulation format. It transmits independent QPSK symbols on two orthogonal polarizations, carrying 4 bits per four-dimensional symbol. In contrast, \acf{PS-QPSK} transmits a QPSK symbol on only one polarization at a time: two bits select the QPSK symbol and a third bit selects the active polarization, resulting in 3 bits per 4D symbol~\cite{Karlsson09}. Compared with \ac{DP-QPSK}, \ac{PS-QPSK} provides an asymptotic power-efficiency gain of $1.76$~dB at the cost of reduced spectral efficiency \cite{Karlsson09}, which makes it attractive for power-limited optical systems.

In coherent \acp{PON}, \ac{PS-QPSK} has recently been proposed to extend the power budget by down-rating a $200$~Gbit/s \ac{DP-QPSK} signal to $150$~Gbit/s \cite{DiRosa25}; the same fallback idea was earlier proposed for long-haul links \cite{Renaudier2012}. However, for \ac{PS-QPSK} to be a practical down-rating option in \ac{DP-QPSK} systems, it must avoid dedicated \ac{PS-QPSK} hardware, which would increase implementation complexity. On the optical side, conventional coherent \ac{DP-QPSK} hardware already supports \ac{PS-QPSK} without a separate modulator or coherent receiver front-end. On the digital and electrical side, at the transmitter, imposing a parity constraint on the four bits mapped to each \ac{DP-QPSK} symbol allows the \ac{DP-QPSK} modulator and its electrical drivers to generate \ac{PS-QPSK} directly \cite{Karlsson09}. At the receiver, a \ac{DP-QPSK} digital signal processing chain has been shown to process the resulting signals, including channel equalization and phase recovery, up to the symbol demapping stage \cite{DiRosa25}.

We show that the \ac{DP-QPSK} demodulation hardware can be reused at the receiver by incorporating the \ac{PS-QPSK} parity constraint into the processing of the \acp{LLR} it produces.
Since the \ac{DP-QPSK} demodulator assumes four independent bits, its \acp{LLR} do not match the \ac{PS-QPSK} signal structure. We compare two \ac{BP}-based strategies that correct for this mismatch. In \ac{SDD}, the channel \acp{LLR} are first refined in a preprocessing step and then passed to the channel decoder. In \ac{JDD}, the parity constraint is integrated into the \ac{BP} decoder itself and enforced in every iteration. Simulations for the $\mathcal{C}(17664,14592)$ \ac{PON} \ac{LDPC} code \cite{pon_ldpc}, used for forward error correction (FEC), show that \ac{SDD} matches the performance of a dedicated \ac{PS-QPSK} demodulator, while \ac{JDD} outperforms it by about $0.23$ dB at a \ac{BER} of $10^{-3}$.
Evaluations with noise measured in a 60~GBaud coherent \ac{PON} testbed \cite{DiRosa25} confirm the gain of \ac{JDD} over \ac{SDD}.

\section{Proposed Receiver Architecture}
\begin{figure}[b]
\centering

\tikzset{
    every picture/.append style={font=\footnotesize, >=latex},
    blk/.style={
        draw,
        thick,
        minimum width=1.5cm,
        minimum height=1.3cm,
        inner sep=2pt,
        align=center
    },
    io/.style={align=center, inner sep=1pt},
    group/.style={
        draw,
        dashed,
        rounded corners,
        thick,
        inner sep=3pt
    }
}

\begin{minipage}[b]{0.58\textwidth}
\centering
\begin{tikzpicture}
\node[blk] (demod) {Reused\\DP-QPSK\\Demodulator};
\node[blk, right=0.9cm of demod] (aux) {BP $(\bm{H}_{\mathrm{aux}})$};
\node[blk, right=1.1cm of aux] (dec) {BP $(\bm{H}_{\mathrm{FEC}})$};
\node[io, right=0.5cm of dec] (out) {Estimated\\codeword $\hat{\bm{x}}$};

\draw[thick, ->] (demod) -- node[above=1pt] {$\bm{L}_{\mathrm{chan}}$} (aux);
\draw[thick, ->] (aux) -- node[above=1pt] {$\bm{L}_{\mathrm{corr}}$} (dec);
\draw[thick, ->] (dec) -- (out);

\node[group, fit=(demod)(aux), label=above:{Demodulation}] {};
\node[group, fit=(dec)(out), label=above:{Decoding}] {};
\end{tikzpicture}

\caption*{(a) Sequential demodulation and decoding (SDD)}
\end{minipage}
\hfill
\begin{minipage}[b]{0.40\textwidth}
\centering
\begin{tikzpicture}
\node[blk] (demod) {Reused\\DP-QPSK\\Demodulator};
\node[blk, right=0.9cm of demod] (jdd) {BP $(\bm{H}_{\mathrm{JDD}})$};
\node[io, right=0.5cm of jdd] (out) {Estimated\\codeword $\hat{\bm{x}}$};

\draw[thick, ->] (demod) -- node[above=1pt] {$\bm{L}_{\mathrm{chan}}$} (jdd);
\draw[thick, ->] (jdd) -- (out);

\node[group, fit=(demod)(jdd)(out),
    label=above:{Joint Demodulation and Decoding}] {};
\end{tikzpicture}

\caption*{(b) Joint demodulation and decoding (JDD)}
\end{minipage}

\caption{Illustration of sequential (a) and joint (b) demodulation and decoding receiver architecture.}
\label{fig:receiver_comparison}
\end{figure}
The proposed receiver reuses the DP-QPSK demodulator for the reception of PS-QPSK signals.
A \ac{DP-QPSK} demodulator assumes four independently transmitted bits and therefore does not exploit the dependency among the four bits of a \ac{PS-QPSK} symbol.
Consequently, the resulting channel LLRs do not correspond to those of a dedicated PS-QPSK demodulator.

This dependency can be expressed as a parity constraint~\cite{Renaudier2012}. Let $M$ denote the number of \ac{PS-QPSK} symbols per FEC frame. 
An FEC codeword of length $n$ occupies $M=n/3$ symbols, where we assume that $n$ is divisible by $3$.
For symbol $j\in \{1,\dots,M\}$, let $\bm{x}_j=(x_{j,1},x_{j,2},x_{j,3},x_{j,4})$ 
denote the four bits passed to the \ac{DP-QPSK} modulator. A \ac{DP-QPSK} modulator generates a
\ac{PS-QPSK} symbol if $x_{j,4}=x_{j,1}\oplus x_{j,2}\oplus x_{j,3}$~\cite{Karlsson09}. 
Hence, every symbol $j$ satisfies $x_{j,1}\oplus x_{j,2}\oplus x_{j,3}\oplus x_{j,4}=0$, which can be described 
 by a binary linear block code $C_{\mathrm{aux}}(4M,3M)$ with \ac{PCM} $\bm{H}_{\mathrm{aux}}=\bm{I}_{M}\otimes[1\,1\,1\,1]\in\mathbb{F}_2^{M\times 4M}$, where $\bm{I}_{M}$ is the identity matrix and $\otimes$ denotes the Kronecker product. Then, row $j$ of $\bm{H}_{\mathrm{aux}}$ enforces the parity constraint of symbol $j$.

In SDD, the channel LLRs $\bm{L}_{\mathrm{chan}}$ are first refined using one BP iteration based on the Tanner graph of $\bm{H}_{\mathrm{aux}}$, which yields the corrected \acp{LLR} $\bm{L}_{\mathrm{corr}}$. 
Since this Tanner graph is cycle-free, a single iteration exactly incorporates the parity constraint and reduces to a per-symbol check-node update that a small dedicated circuit can implement instead of a general \ac{BP} decoder. The corrected \acp{LLR} $\bm{L}_{\mathrm{corr}}$ are passed to the channel decoder for the $\mathcal{C}(17664,14592)$ \ac{PON} \ac{LDPC} code with \ac{PCM} $\bm{H}_\mathrm{FEC}$, as shown in Fig.~\ref{fig:receiver_comparison}\,(a).

While \ac{SDD} applies the parity constraint once before decoding, \ac{JDD} integrates it into the channel decoder itself.
To this end, a zero column, corresponding to $x_{j,4}$, is inserted after every third column of the PCM $\bm{H}_{\mathrm{FEC}}$ of the FEC code, giving $\bm{H}'_{\mathrm{FEC}}$. Vertical concatenation with $\bm{H}_{\mathrm{aux}}$ yields
    $\bm{H}_{\mathrm{JDD}} = \begin{bmatrix} \bm{H}'_{\mathrm{FEC}} \\ \bm{H}_{\mathrm{aux}} \end{bmatrix}$.
Thus, BP decoding using $\bm{H}_{\mathrm{JDD}}$ enforces the parity constraint in every iteration,
 as shown in Fig.~\ref{fig:receiver_comparison}\,(b).

For a fixed schedule, the complexity of \ac{BP} scales approximately linearly with the number of non-zero entries $E$ in the PCM used for decoding and the number of iterations $I$~\cite{burg_vlsi_tradeoffs}.
  We approximate the average complexity as
   ${C_{\mathrm{avg,SDD}}=E_{\mathrm{aux}}+E_{\mathrm{FEC}}\cdot I_{\mathrm{avg,SDD}}}$ for \ac{SDD}
    and $C_{\mathrm{avg,JDD}}=E_{\mathrm{JDD}}\cdot I_{\mathrm{avg,JDD}}$ for \ac{JDD}, where $I_{\mathrm{avg}}$
     is the average number of iterations until the decoder finds a valid codeword or reaches the maximum number of iterations.
\vspace*{-0.5em}
\section{Results and Discussion}
\begin{wrapfigure}[16]{R}{0.4\textwidth}
\centering
    \begin{tikzpicture}
    \footnotesize
    \begin{axis}[
        width=6.7cm,
        height=5.7cm,
        ymode=log,
        grid=major,
        yminorticks=true,
        xmin=2.4,
        xmax=3,
        ymax=1e-1,
        ymin=1e-6,
        minor x tick num=4,
        legend cell align={left},
        xlabel={$E_\mathrm{b}/N_0$ (dB)},
        ylabel={BER},%
        xlabel style={font=\small},
        ylabel style={font=\small},
        legend style={at={(0.03,0.03)},anchor=south west,font=\scriptsize},
        clip mode=individual
    ]
        \input{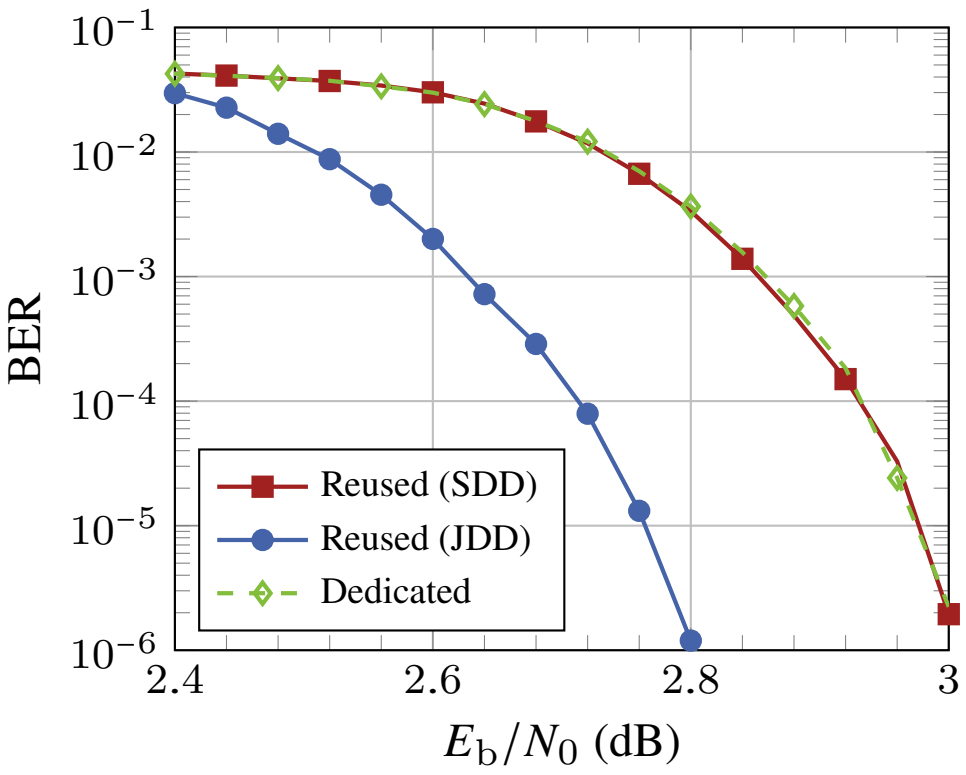}   
    \end{axis}
    \end{tikzpicture}
    \captionsetup{width=\linewidth}
    \caption{%
    Simulated BER of the reused \ac{DP-QPSK} demodulator with \ac{SDD} and \ac{JDD} (100 \ac{BP} iterations) compared to a dedicated \ac{PS-QPSK} demodulator.}
    \label{fig:diagram}
\end{wrapfigure}

To assess the proposed receiver architectures, we first evaluate the \ac{BER} and the average complexity by Monte Carlo simulations over an \ac{AWGN} channel. Then, we validate the simulation results using experimental data.
We use the $\mathcal{C}(17664,14592)$ PON \ac{LDPC} code \cite{pon_ldpc} and decode, unless stated otherwise, using the layered \ac{SPA} \cite{1363033}.
\begin{figure}[b]
    \centering
    \begin{minipage}[t]{0.41\textwidth}
        \centering
        \definecolor{mycolor1}{rgb}{0.14900,0.54900,0.86600}%
\definecolor{mycolor2}{rgb}{0.96000,0.46600,0.16000}%
\definecolor{mycolor3}{rgb}{1.00000,0.90900,0.39200}%
\definecolor{mycolor4}{rgb}{0.75200,0.36000,0.98400}%
\definecolor{mycolor5}{rgb}{0.28600,0.85800,0.25000}%
\definecolor{mycolor6}{rgb}{0.42300,0.95600,1.00000}%
\definecolor{mycolor7}{rgb}{0.85098,0.85098,0.85098}%
\definecolor{mycolor8}{rgb}{0.07059,0.07059,0.07059}%
\begin{tikzpicture}

\footnotesize

\pgfplotsset{
    sdd/.style={
        color=KITred, thick, mark=square*, mark size=1.7pt
    },
    jdd/.style={
        color=KITblue, thick, mark=*, mark size=1.7pt
    },
    jdd10/.style={
        color=KITgreen, thick, mark=o, mark size=1.7pt
    },
    sdd13/.style={
        color=KITbrown, thick, mark=+, mark size=1.9pt
    },
    sdd134/.style={
        color=KITorange, thick, mark=triangle, mark size=1.7pt
    }
}

\begin{axis}[%
width=5.6cm,
height=4.1cm,
at={(1.454in,0.741in)},
scale only axis,
xmin=2.34,
xmax=3,
xlabel={$E_\mathrm{b}/N_0$ (dB)},
ymode=log,
ymin=1e-06,
ymax=1e-01,
ylabel={BER},
xlabel style={font=\small},
ylabel style={font=\small},
minor x tick num=4,
xmajorgrids,
legend cell align={left},
ymajorgrids,
legend style={at={(0.03,0.03)},anchor=south west, font=\scriptsize},
clip mode=individual
]

\addplot [sdd13]
   table[row sep=crcr]{%
2	0.0549965183423913\\
2.04	0.0537858072916667\\
2.08	0.0526750452898551\\
2.12	0.0515876358695652\\
2.16	0.0502683706974638\\
2.2	0.0489164968297101\\
2.24	0.0477561141304348\\
2.28	0.0465978826992754\\
2.32	0.0453553555253623\\
2.36	0.0439883661684783\\
2.4	0.0426360677083333\\
2.44	0.0410934386322464\\
2.48	0.0394151033631735\\
2.52	0.0372762516510047\\
2.56	0.0352038367615921\\
2.6	0.031444165099274\\
2.64	0.0270805384832967\\
2.68	0.02210719050043\\
2.72	0.0158159200405372\\
2.76	0.010378075759957\\
2.8	0.00617692662832664\\
2.84	0.00294792794214926\\
2.88	0.00128647322155195\\
2.92	0.000461003741107853\\
2.96    0.000158310472961835\\
3   2.8629403857162e-05\\
};

\addplot [sdd]
  table[row sep=crcr]{%
2	0.0549720052083333\\
2.04	0.053813915307971\\
2.08	0.052645606884058\\
2.12	0.0515186254528986\\
2.16	0.0503194633152174\\
2.2	0.0490579993206522\\
2.24	0.0477917798913043\\
2.28	0.0466360960144928\\
2.32	0.0453380604619565\\
2.36	0.0437498867753623\\
2.4	0.0426496829710145\\
2.44	0.0410823406140275\\
2.48	0.0390520588583993\\
2.52	0.0371740866398466\\
2.56	0.0341865255048038\\
2.6	0.0301496906456146\\
2.64	0.0244583822378717\\
2.68	0.0176160595193523\\
2.72	0.011744884398252\\
2.76	0.00668759180899238\\
2.8	0.00335103785040898\\
2.84	0.00138883581123416\\
2.88	0.000487833752011584\\
2.92	0.000150225879484857\\
2.96    3.28310472961835e-05\\
3   1.94681957304268e-06\\
};

\addplot [sdd134]
  table[row sep=crcr]{%
2	0.054998924365942\\
2.04	0.0538447124094203\\
2.08	0.0526749603713768\\
2.12	0.0515060858242754\\
2.16	0.0502627094655797\\
2.2	0.0491893965126812\\
2.24	0.0478502604166667\\
2.28	0.0464290647644928\\
2.32	0.0452133152173913\\
2.36	0.0438521286231884\\
2.4	0.042587352807971\\
2.44	0.0411277049552483\\
2.48	0.0393559805197152\\
2.52	0.0370645511693739\\
2.56	0.0340005295786692\\
2.6	0.029875926076141\\
2.64	0.0245917862871999\\
2.68	0.0182307729132652\\
2.72	0.0116418481566698\\
2.76	0.00660397521908627\\
2.8	0.00323953435860053\\
2.84	0.00135347513139718\\
2.88	0.000492081522910451\\
2.92	0.000151445207621479\\
2.96    2.9310472961835e-05\\
3   1.5649280537164e-06\\
};
\addplot [jdd10]
  table[row sep=crcr]{%
2	0.0538408061594203\\
2.04	0.0526115545742754\\
2.08	0.0513368432971014\\
2.12	0.0500822860054348\\
2.16	0.0487580106431159\\
2.2	0.0472572463768116\\
2.24	0.0456938405797101\\
2.28	0.0442586050724638\\
2.32	0.0422723901721015\\
2.36	0.0394512001811594\\
2.4	0.0368049705615942\\
2.44	0.0322633038949275\\
2.48	0.026337890625\\
2.52	0.020372997699764\\
2.56	0.0139788944757671\\
2.6	0.00858637017986542\\
2.64	0.00430394120913996\\
2.68	0.00210838078182494\\
2.72	0.000867593190271559\\
2.76	0.000257594483542737\\
2.8	6.98487574792249e-05\\
2.84	1.70072387080637e-05\\
2.88	4.08363499096675e-06\\
2.92	2.21380398076947e-07\\
};

\addplot [color=KITpurple, solid,mark repeat=2, mark phase=2, thick, mark=star, mark options={solid}]
  table[row sep=crcr]{%
2	0.0537127207880435\\
2.04	0.0525529891304348\\
2.08	0.0512543591485507\\
2.12	0.0500075577445652\\
2.16	0.0486518908514493\\
2.2	0.0471447010869565\\
2.24	0.0456719882246377\\
2.28	0.0433949275362319\\
2.32	0.0398845674818841\\
2.36	0.0357784759963768\\
2.4	0.0296986526268116\\
2.44	0.0222695073909429\\
2.48	0.0154381485650526\\
2.52	0.00933747711252699\\
2.56	0.00474730204277525\\
2.6	0.00204490557751427\\
2.64	0.000901305015221755\\
2.68	0.000226650247548263\\
2.72	6.78561088592936e-05\\
2.76	9.77226273550328e-06\\
2.8	9.98139840903336e-07\\
2.84	0\\
2.88	0\\
2.92	9.70816831022429e-08\\
};
\addplot [jdd,mark repeat=2, mark phase=1,]
  table[row sep=crcr]{%
2	0.0537978374094203\\
2.04	0.0525580842391304\\
2.08	0.0513031589673913\\
2.12	0.0500657835144928\\
2.16	0.0487205332880435\\
2.2	0.0472826936141304\\
2.24	0.0455113507699275\\
2.28	0.0434699388586956\\
2.32	0.0403645833333333\\
2.36	0.0352589164402174\\
2.4	0.0296672044836957\\
2.44	0.0227014551905877\\
2.48	0.0140081387014723\\
2.52	0.00875777092532835\\
2.56	0.00453985210402757\\
2.6	0.0020053292811445\\
2.64	0.000722527752916608\\
2.68	0.000287692957208156\\
2.72	7.92509665854815e-05\\
2.76	1.31579176617077e-05\\
2.8	1.19463950197543e-06\\
2.84	1.20779993521141e-07\\
2.88	0\\
2.92	0\\
};

\end{axis}
\end{tikzpicture}%
        \captionsetup{width=0.95\linewidth}
        \captionof{figure}{BER of \ac{JDD} and \ac{SDD} for different maximum numbers of \ac{BP} iterations (PON LDPC code).}
        \label{fig:iterations}
    \end{minipage}\hfill
    \begin{minipage}[t]{0.57\textwidth}
        \centering
        \definecolor{mycolor1}{rgb}{0.14900,0.54900,0.86600}%
\definecolor{mycolor2}{rgb}{0.96000,0.46600,0.16000}%
\definecolor{mycolor3}{rgb}{0.85098,0.85098,0.85098}%
\definecolor{mycolor4}{rgb}{0.07059,0.07059,0.07059}%
\begin{tikzpicture}

\footnotesize

\pgfplotsset{
    sdd/.style={
        color=KITred, thick, mark=square*, mark size=1.7pt
    },
    jdd/.style={
        color=KITblue, thick, mark=*, mark size=1.7pt
    },
    jdd10/.style={
        color=KITgreen, thick, mark=o, mark size=1.7pt
    },
    sdd13/.style={
        color=KITbrown, thick, mark=+, mark size=1.9pt
    },
    sdd134/.style={
        color=KITorange, thick, mark=triangle, mark size=1.7pt
    }
}

\begin{axis}[%
width=5cm,
height=4.1cm,
at={(1.454in,0.741in)},
scale only axis,
xmin=2.3,
xmax=2.9,
xlabel={$E_\mathrm{b}/N_0$ (dB)},
legend cell align={left},
ymin=0,
ymax=10000000,
xlabel style={font=\small},
ylabel style={font=\small},
minor x tick num=4,
ylabel={Complexity},
ytick scale label code/.code={$\times 10^{7}$},
xmajorgrids,
ymajorgrids,
legend style={at={(0.99,0.92)}, anchor=north east, font=\scriptsize, fill=white, draw=black, legend cell align=left, align=left}
]
\addplot [sdd13,mark repeat=2, mark phase=2,forget plot=true]
  table[row sep=crcr]{%
2	938752\\
2.04	938752\\
2.08	938752\\
2.12	938752\\
2.16	938752\\
2.2	938752\\
2.24	938752\\
2.28	938752\\
2.32	938752\\
2.36	938752\\
2.4	938752\\
2.44	938752\\
2.48	938716.817591204\\
2.52	938576.701195219\\
2.56	937883.293188549\\
2.6	934612.803059273\\
2.64	925345.501805054\\
2.68	909392.613645539\\
2.72	873263.627906977\\
2.76	823301.253731343\\
2.8	764527.01939488\\
2.84	693467.883817427\\
2.88	624329.413819997\\
2.92	564979.882960413\\
};
\addplot [sdd13, loosely dashed, no markers, forget plot=true]
  coordinates {(2,938752) (4,938752)};

\addplot [sdd,forget plot=true]
  table[row sep=crcr]{%
2	7063552\\
2.04	7063552\\
2.08	7063552\\
2.12	7063552\\
2.16	7063552\\
2.2	7063552\\
2.24	7063552\\
2.28	7063552\\
2.32	7063552\\
2.36	7063552\\
2.4	7063552\\
2.44	7048671.84047856\\
2.48	7018736.13485374\\
2.52	6934817.625\\
2.56	6715704.80898876\\
2.6	6269490.73873874\\
2.64	5483836.00144456\\
2.68	4394660.71905275\\
2.72	3328447.39656129\\
2.76	2306805.00277837\\
2.8	1539580.50644428\\
2.84	1035156.81010938\\
2.88	755979.384888315\\
2.92	609423.103485777\\
};
\addplot [sdd, dashed, no markers, forget plot=true]
  coordinates {(2,7063552) (4,7063552)};

\addplot [sdd134,forget plot=true]
  table[row sep=crcr]{%
2	9457152\\
2.04	9457152\\
2.08	9457152\\
2.12	9457152\\
2.16	9457152\\
2.2	9457152\\
2.24	9457152\\
2.28	9457152\\
2.32	9457152\\
2.36	9457152\\
2.4	9457152\\
2.44	9448646.35846231\\
2.48	9437102.92269327\\
2.52	9255279.22844618\\
2.56	8945963.94029851\\
2.6	8300880.78464819\\
2.64	7271322.84696474\\
2.68	5846855.92211405\\
2.72	4185142.65693431\\
2.76	2801099.40280266\\
2.8	1776887.14946712\\
2.84	1139564.2513642\\
2.88	798082.296613594\\
2.92	623500.71902583\\
};
\addplot [sdd134, loosely dashed, no markers, forget plot=true,]
  coordinates {(2,9457152) (4,9457152)};

\addplot [jdd10,mark repeat=2, mark phase=1,forget plot=true]
  table[row sep=crcr]{%
2	939520\\
2.04	939520\\
2.08	939520\\
2.12	939520\\
2.16	939520\\
2.2	939520\\
2.24	939520\\
2.28	939520\\
2.32	939520\\
2.36	939332.096\\
2.4	939332.096\\
2.44	938721.408\\
2.48	935714.944\\
2.52	928163.164835165\\
2.56	910701.805486284\\
2.6	881452.444444444\\
2.64	850277.029683698\\
2.68	798721.173235564\\
2.72	751772.066445183\\
2.76	704064.65673618\\
2.8	665557.941485371\\
2.84	629977.070661022\\
2.88	597522.751592357\\
2.92	570915.53175347\\
};
\addplot [jdd10, dashed, no markers, forget plot=true]
  coordinates {(2,939520) (4,939520)};
\addplot [jdd,forget plot=true]
  table[row sep=crcr]{%
2	9395200\\
2.04	9395200\\
2.08	9395200\\
2.12	9395200\\
2.16	9395200\\
2.2	9384724.352\\
2.24	9350854.656\\
2.28	9253426.432\\
2.32	8962269.184\\
2.36	8304135.424\\
2.4	7373024.128\\
2.44	6172309.18444666\\
2.48	4411924.43430838\\
2.52	3267217.5\\
2.56	2231052.10486891\\
2.6	1562239.17631918\\
2.64	1147476.59371614\\
2.68	913958.785791173\\
2.72	798583.315215382\\
2.76	720512.848044454\\
2.8	668811.451099318\\
2.84	629163.716013316\\
2.88	597901.70934602\\
2.92	570594.09813011\\
};
\addplot [jdd, dashed, no markers, forget plot=true]
  coordinates {(2,9395200) (4,9395200)};

\addlegendimage{black, solid}
\addlegendentry{average}

\addlegendimage{black, dashed}
\addlegendentry{worst-case}

\end{axis}
\end{tikzpicture}%
%
        \hspace{0.1cm}%
        \raisebox{2.635cm}[0pt][0pt]{%
        \begin{tikzpicture}
        \begin{axis}[
            hide axis, scale only axis, width=0.1cm, height=0.1cm,
            xmin=0, xmax=1, ymin=0, ymax=1,
            legend cell align={left},
            legend style={at={(0,1cm)}, anchor=north west, font=\scriptsize,
                          draw=black, fill=white, inner sep=2pt}
        ]
        \addlegendimage{sdd13}  \addlegendentry{SDD (13 it.)}
        \addlegendimage{sdd}    \addlegendentry{SDD (100 it.)}
        \addlegendimage{sdd134} \addlegendentry{SDD (134 it.)}
        \addlegendimage{jdd10}  \addlegendentry{JDD (10 it.)}
        \addlegendimage{jdd50}  \addlegendentry{JDD (50 it.)}
        \addlegendimage{jdd}    \addlegendentry{JDD (100 it.)}
        \end{axis}
        \end{tikzpicture}}
        \par\vspace{-0.0cm}
        \captionsetup{width=0.8\linewidth}
        \captionof{figure}{Average (solid) and worst-case (dashed) complexity of \ac{SDD} and \ac{JDD}, in message updates per frame.}
        \label{fig:complexity}
    \end{minipage}
\end{figure}

Fig.~\ref{fig:diagram} shows the \ac{BER} of \ac{SDD} and \ac{JDD} for the PON LDPC code versus a dedicated \ac{PS-QPSK} demodulator. Over the considered $E_\mathrm{b}/N_0$ range, the performance of \ac{SDD} is identical (up to statistical differences) to the dedicated demodulator. A single \ac{BP} iteration on $\bm{H}_{\mathrm{aux}}$ compensates for the \ac{LLR} mismatch of the reused \ac{DP-QPSK} demodulator, allowing its reuse for \ac{PS-QPSK} reception.

\ac{JDD} consistently outperforms the dedicated demodulator over the considered $E_\mathrm{b}/N_0$ range, with a gain of about 0.23 dB at a \ac{BER} of $10^{-3}$. This gain is obtained by enforcing the modulation-induced parity constraint in every \ac{BP} iteration.

Fig.~\ref{fig:iterations} shows the \ac{BER} of \ac{JDD} for different maximum numbers of \ac{BP} iterations. Increasing the maximum beyond 50 iterations yields no significant improvement. Moreover, \ac{JDD} with only 10 iterations already outperforms \ac{SDD} with 100 iterations, with a gain of about 0.14 dB at a \ac{BER} of $10^{-3}$.

\begin{wrapfigure}[17]{R}{0.55\textwidth}
    \centering
    \definecolor{mycolor1}{rgb}{0.14900,0.54900,0.86600}%
\definecolor{mycolor2}{rgb}{0.96000,0.46600,0.16000}%
\definecolor{mycolor3}{rgb}{1.00000,0.90900,0.39200}%
\definecolor{mycolor4}{rgb}{0.75200,0.36000,0.98400}%
\definecolor{mycolor5}{rgb}{0.28600,0.85800,0.25000}%
\definecolor{mycolor6}{rgb}{0.42300,0.95600,1.00000}%
\definecolor{mycolor7}{rgb}{0.85098,0.85098,0.85098}%
\definecolor{mycolor8}{rgb}{0.07059,0.07059,0.07059}%
\begin{tikzpicture}

\footnotesize

\makeatletter
\pgfdeclareplotmark{halfsquare2*}{%
  \pgfpathrectanglecorners
    {\pgfqpoint{-\pgfplotmarksize}{0pt}}
    {\pgfqpoint{ \pgfplotmarksize}{\pgfplotmarksize}}
  \pgfusepathqfill
  \ifx\pgf@mark@color@none\pgf@mark@color
  \else
    \pgfscope
      \pgf@set@mark@color
      \pgfpathrectanglecorners
        {\pgfqpoint{-\pgfplotmarksize}{-\pgfplotmarksize}}
        {\pgfqpoint{ \pgfplotmarksize}{0pt}}
      \pgfusepathqfill
    \endpgfscope
  \fi
  \pgfpathrectanglecorners
    {\pgfqpoint{-\pgfplotmarksize}{-\pgfplotmarksize}}
    {\pgfqpoint{ \pgfplotmarksize}{\pgfplotmarksize}}
  \pgfusepathqstroke
}
\makeatother

\pgfplotsset{
    sdd/.style={
        color=KITred, thick, mark=square*, mark size=1.7pt
    },
    sddnms/.style={
        color=KITred!80!, thick, mark=halfsquare2*, mark size=1.7pt
    },
    jdd/.style={
        color=KITblue, thick, mark=*, mark size=1.7pt
    },
    jddnms/.style={
        color=KITblue!80!, thick, mark=halfcircle*, mark size=1.7pt
    },
    jdd10/.style={
        color=KITgreen, thick, mark=o, mark size=1.7pt
    }
}

\begin{axis}[%
width=0.81\linewidth,
height=5.2cm,
at={(1.454in,0.741in)},
scale only axis,
xmin=2.4,
xmax=2.9,
xlabel={$E_\mathrm{b}/N_0$ (dB)},
ymode=log,
ymin=1e-06,
ymax=1e-01,
ylabel={BER},
xlabel style={font=\small},
ylabel style={font=\small},
xmajorgrids,
ymajorgrids,
legend cell align={left},
legend style={at={(0.03,0.03)},anchor=south west, font=\scriptsize}
]
\addplot [jdd, forget plot]
table[row sep=crcr]{%
2	0.0537978374094203\\
2.04	0.0525580842391304\\
2.08	0.0513031589673913\\
2.12	0.0500657835144928\\
2.16	0.0487205332880435\\
2.2	0.0472826936141304\\
2.24	0.0455113507699275\\
2.28	0.0434699388586956\\
2.32	0.0403645833333333\\
2.36	0.0352589164402174\\
2.4	0.0296672044836957\\
2.44	0.0227014551905877\\
2.48	0.0140081387014723\\
2.52	0.00875777092532835\\
2.56	0.00453985210402757\\
2.6	0.0020053292811445\\
2.64	0.000722527752916608\\
2.68	0.000287692957208156\\
2.72	7.92509665854815e-05\\
2.76	1.31579176617077e-05\\
2.8	1.19463950197543e-06\\
2.84	1.20779993521141e-07\\
2.88	0\\
2.92	0\\
};

\addplot [jdd, dashed, mark options={solid}, forget plot] 
table[row sep=crcr]{%
2	0.0522816462862319\\
2.04	0.0510018682065217\\
2.08	0.049810207201087\\
2.12	0.0483084522192029\\
2.16	0.046991111865942\\
2.2	0.0454546252264493\\
2.24	0.0434658061594203\\
2.28	0.0409735903532609\\
2.32	0.0369168365036232\\
2.36	0.0313538882732547\\
2.4	0.0239323985036937\\
2.44	0.0172019042510151\\
2.48	0.0106740909284\\
2.52	0.0056422007362702\\
2.56	0.00260794082125604\\
2.6	0.00105522753650117\\
2.64	0.00039856238633872\\
2.68	9.97808463140477e-05\\
2.72	1.90181133326027e-05\\
2.76	1.7997023416785e-06\\
2.8	2.37604899448298e-07\\
2.84	0\\
2.88	0\\
2.92	0\\
};

\addplot [sdd, forget plot]
table[row sep=crcr]{%
2	0.0549720052083333\\
2.04	0.053813915307971\\
2.08	0.052645606884058\\
2.12	0.0515186254528986\\
2.16	0.0503194633152174\\
2.2	0.0490579993206522\\
2.24	0.0477917798913043\\
2.28	0.0466360960144928\\
2.32	0.0453380604619565\\
2.36	0.0437498867753623\\
2.4	0.0426496829710145\\
2.44	0.0410823406140275\\
2.48	0.0390520588583993\\
2.52	0.0371740866398466\\
2.56	0.0341865255048038\\
2.6	0.0301496906456146\\
2.64	0.0244583822378717\\
2.68	0.0176160595193523\\
2.72	0.011744884398252\\
2.76	0.00668759180899238\\
2.8	0.00335103785040898\\
2.84	0.00138883581123416\\
2.88	0.000487833752011584\\
2.92	0.000150225879484857\\
2.96    3.28310472961835e-05\\
3   1.94681957304268e-06\\
};

\addplot [sdd, dashed, mark options={solid}, forget plot]
table[row sep=crcr]{%
2	0.0537924875452899\\
2.04	0.0525782665307971\\
2.08	0.0514664288949275\\
2.12	0.0501403985507246\\
2.16	0.0490046705163043\\
2.2	0.0477692764945652\\
2.24	0.0465734544836957\\
2.28	0.0453208220108696\\
2.32	0.0440605185688406\\
2.36	0.0425968514836784\\
2.4	0.0411270548886815\\
2.44	0.0395512398492927\\
2.48	0.0372605025116289\\
2.52	0.0345018671908144\\
2.56	0.0310494699187382\\
2.6	0.0252529020177295\\
2.64	0.0194779964660209\\
2.68	0.0126079088746719\\
2.72	0.00754465326378342\\
2.76	0.00375659196397309\\
2.8	0.0016713141593237\\
2.84	0.000630323692148018\\
2.88	0.000202447024940422\\
2.92	5.54634505619445e-05\\
2.96    7.39571826403952e-06\\
3   5.02843190752614e-07\\
};
\addplot [jddnms, dashed, mark options={solid}, forget plot]
table[row sep=crcr]{%
2	0.053754783740942\\
2.04	0.0526225656702899\\
2.08	0.0513999943387681\\
2.12	0.049960060009058\\
2.16	0.0486401437952899\\
2.2	0.047289402173913\\
2.24	0.0455219655797101\\
2.28	0.0432261379076087\\
2.32	0.0404524173460145\\
2.36	0.0379993237077114\\
2.4	0.0321944720574495\\
2.44	0.0278223688965991\\
2.48	0.0175500785383598\\
2.52	0.01118628487385411\\
2.56	0.00593528504828673\\
2.6	0.00299080180910831\\
2.64	0.001153626053615895\\
2.68	0.000495686587798024\\
2.72	0.000151528476930184\\
2.76	3.51619176287562e-05\\
2.8	4.1255803610171e-06\\
2.84	6.24793061827459e-07\\
2.88	0\\
2.92	0\\
};

\addplot [jddnms, forget plot] table[row sep=crcr]{%
2	0.0542941856302714\\
2.04	0.0538461720593846\\
2.08	0.0516052748321691\\
2.12	0.0504317092845621\\
2.16	0.0487152630491782\\
2.2	0.0443590271684305\\
2.24	0.0446837492506187\\
2.28	0.0439268143720594\\
2.32	0.0400429381652740\\
2.36	0.0362176584901362\\
2.4	0.0285914263071854\\
2.44	0.0297602839165427\\
2.48	0.0219385746201938\\
2.52	0.01468251490732681\\
2.56	0.00848372610593841\\
2.6	0.00452741568320476\\
2.64	0.001815680394726158\\
2.68	0.000867421953804732\\
2.72	0.000341269057318426\\
2.76	8.33951078264136e-05\\
2.8	9.15419382670541e-06\\
2.84	9.26847190532684e-07\\
2.88	0\\
2.92	0\\
};

\addplot [sddnms, dashed, mark options={solid}, forget plot]
table[row sep=crcr]{%
2	0.0548913609601449\\
2.04	0.0537682857789855\\
2.08	0.0527256000905797\\
2.12	0.0513408061594203\\
2.16	0.0502598505434783\\
2.2	0.0490578860960145\\
2.24	0.0479215070199275\\
2.28	0.0465697463768116\\
2.32	0.0452402060688406\\
2.36	0.0439819689764493\\
2.4	0.0426856600996377\\
2.44	0.0410810794624519\\
2.48	0.0392306727179509\\
2.52	0.0373070989724166\\
2.56	0.034723493689716\\
2.6	0.0309362045283243\\
2.64	0.0258223997218562\\
2.68	0.0206032601319454\\
2.72	0.0151310182090575\\
2.76	0.00897615936900049\\
2.8	0.00482695315637951\\
2.84	0.00242166727580917\\
2.88	0.000821931008913269\\
2.92	0.000284846462548712\\
};

\addplot [sddnms, forget plot] table[row sep=crcr]{%
2	0.055010643115942\\
2.04	0.0538433254076087\\
2.08	0.0526186594202899\\
2.12	0.0515219089673913\\
2.16	0.050320652173913\\
2.2	0.0490260416666667\\
2.24	0.047755859375\\
2.28	0.0466443614130435\\
2.32	0.0453482789855072\\
2.36	0.0437548686594203\\
2.4	0.0426417289402174\\
2.44	0.0410684725996377\\
2.48	0.0394588428442029\\
2.52	0.037692097304869\\
2.56	0.0353475459900972\\
2.6	0.032317939724954\\
2.64	0.0290257006153249\\
2.68	0.0238706283458866\\
2.72	0.0186867907473277\\
2.76	0.0125512190631761\\
2.8	0.00814400554395845\\
2.84	0.00455605655583556\\
2.88	0.00178944272461131\\
2.92	0.000579596818217392\\
};

\addlegendimage{jdd}
\addlegendentry{JDD}
\addlegendimage{jddnms}
\addlegendentry{JDD (NMS)}
\addlegendimage{sdd}
\addlegendentry{SDD}
\addlegendimage{sddnms}
\addlegendentry{SDD (NMS)}
\addlegendimage{black, thick}
\addlegendentry{AWGN}
\addlegendimage{black, thick, dashed}
\addlegendentry{Measured noise}
\end{axis}
\end{tikzpicture}%
\captionsetup{width=\linewidth}
    \caption{
    BER of SDD and JDD under AWGN (solid) and with noise measured in the coherent-PON testbed of \cite{DiRosa25} (dashed), and JDD with normalized min-sum (NMS) decoding (normalization factor $3/4$); PON code, 100 iterations.
    }
    \label{fig:FER_LAB}
\end{wrapfigure}
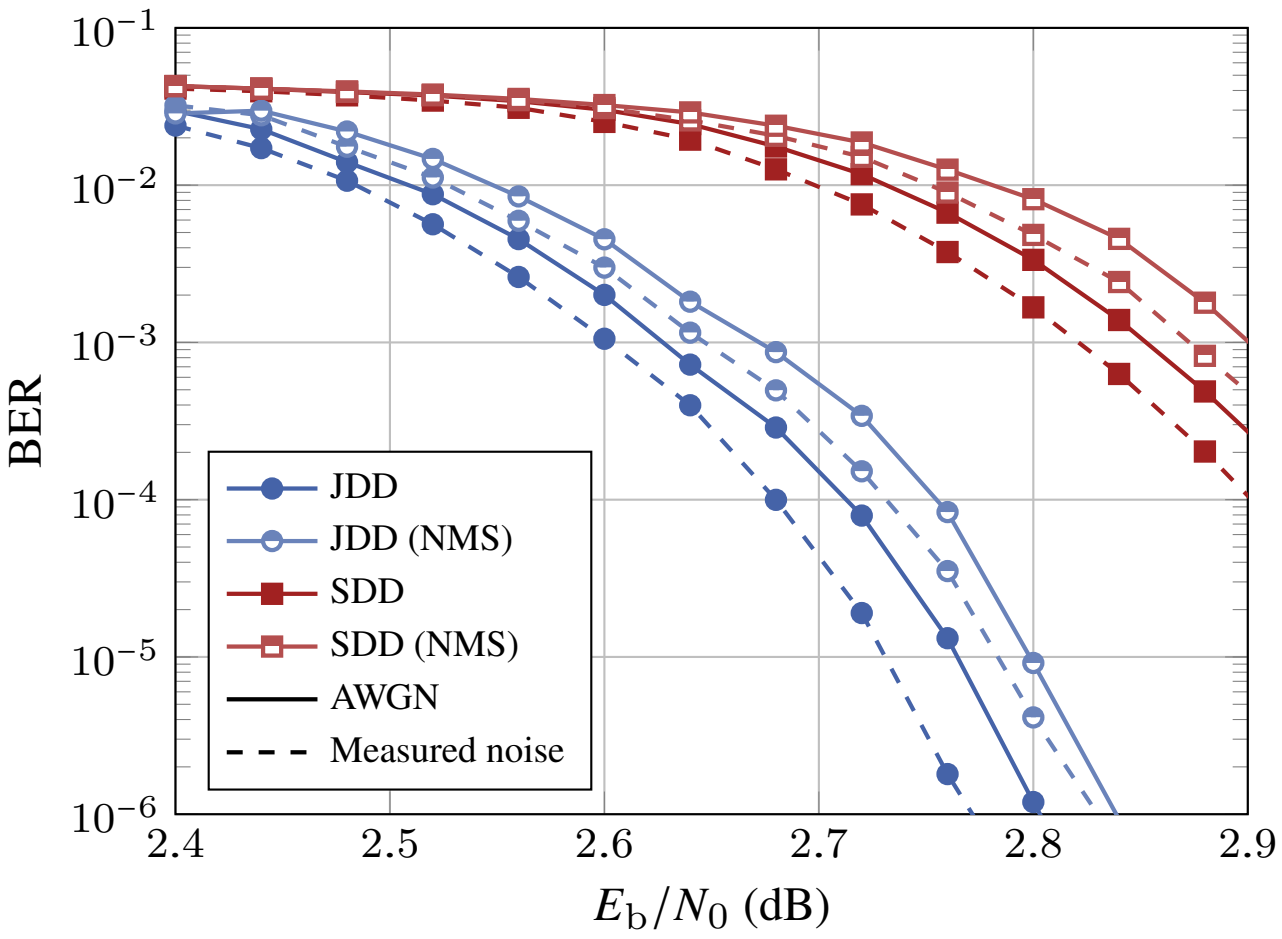

Fig.~\ref{fig:complexity} shows the average (solid) and worst-case (dashed) complexity of \ac{SDD} and \ac{JDD}. For the same maximum number of iterations, \ac{JDD} has a higher worst-case complexity than \ac{SDD}. However, its average complexity is lower than that of \ac{SDD} for $E_\mathrm{b}/N_0 \geq 2.44$~dB, because \ac{JDD} terminates after fewer iterations on average. Limiting \ac{JDD} to 10 iterations reduces the worst-case complexity by a factor of 10 compared to \ac{JDD} with 100 iterations and by a factor of about 7.5 compared to \ac{SDD}. \ac{JDD} with 10 iterations is also less complex than \ac{SDD} on average over the entire $E_\mathrm{b}/N_0$ range, while achieving a lower \ac{BER} (Fig.~\ref{fig:iterations}). Even at approximately equal worst-case complexity, i.e., \ac{SDD} with 13 and 134 iterations versus \ac{JDD} with 10 and 100 iterations, \ac{JDD} achieves a gain of about 0.18~dB and 0.22~dB, respectively, at a \ac{BER} of $10^{-3}$ (Figs.~\ref{fig:iterations} and~\ref{fig:complexity}).

We further evaluate \ac{JDD} on experimental data from the 60~GBaud coherent \ac{PON} downstream setup of \cite{DiRosa25}. At the transmitter side, frames of 720576 bits are mapped to \ac{PS-QPSK}, \ac{DP-QPSK} pilot symbols are added, pulse shaping and upsampling to $120$ GSa/s are performed and the digital waveforms are loaded into an arbitrary waveform generator. The signal is modulated with a DP-IQ modulator, transmitted over $20$ km of single-mode fiber, and attenuated in front of the receiver to test variable received optical power (ROP) values, between $-37.3$ dBm and $-30.8$ dBm. The signal is received with a $40$ GHz optical receiver front-end and sampled with a $100$ GSa/s oscilloscope. 50 consecutive frames are sampled and pre-processed to perform pilot-aided channel equalization, frame synchronization, phase recovery and pilot symbol removal. For each ROP, the ${\approx 12\cdot10^{6}}$ \ac{PS-QPSK} symbols are passed to the JDD stage.
The ROP range corresponds to a pre-FEC hard-decision \ac{BER} from $2\cdot 10^{-2}$ to $10^{-5}$. 
The noise samples are extracted from the experimental data by subtracting the aligned transmit symbols from the corresponding received symbols. The resulting noise samples are normalized to unit variance and scaled to obtain the desired \(E_\mathrm{b}/N_0\) operating points. Synthetic received frames are generated by adding the scaled empirical noise samples to newly generated PS-QPSK codewords, allowing the performance to be evaluated using experimentally derived noise statistics over a larger number of frames~\cite{5960770}.

Fig.~\ref{fig:FER_LAB} compares the \ac{BER} of \ac{SDD} and \ac{JDD} under \ac{AWGN} with that obtained using the measured noise. Both schemes shift by about 0.03~dB toward lower $E_\mathrm{b}/N_0$ values, so the gain of \ac{JDD} over \ac{SDD} is preserved. At a \ac{BER} of $10^{-3}$ with the measured noise, \ac{JDD} with normalized min-sum decoding loses about 0.04~dB compared with \ac{SPA} but still outperforms \ac{SPA}-based \ac{SDD} by about 0.17~dB. The gain thus persists for a practical decoder.

\vspace*{-0.5em}
\section{Conclusion}
\vspace*{-0.5em}

By incorporating the parity constraint of \acf{PS-QPSK} into the receiver, we enable the reuse of \acf{DP-QPSK} demodulation hardware, supporting \ac{PS-QPSK} as a fallback for systems using \ac{DP-QPSK}, without requiring dedicated demodulation hardware. \Acf{SDD} attains the same \ac{BER} as a dedicated \ac{PS-QPSK} demodulator and \ac{JDD} outperforms it by about 0.23~dB. Moreover, \ac{JDD} limited to 10 iterations outperforms \ac{SDD} at lower decoding complexity. 
Simulations with noise measured in a coherent PON testbed confirm the performance of \ac{JDD}.

\vspace*{1ex}
\footnotesize{\noindent{\bf{Acknowledgements}}:
This work received funding from the German Federal Ministry of Research, Technology and Space (BMFTR) under grant agreement 16KIS2081 (PONGO).}
\vspace*{-2ex}
\footnotesize 
\bibliography{IEEEabrv, sample}

\begin{thebibliography}{1}
\providecommand{\url}[1]{#1}
\csname url@samestyle\endcsname
\providecommand{\newblock}{\relax}
\providecommand{\bibinfo}[2]{#2}
\providecommand{\BIBentrySTDinterwordspacing}{\spaceskip=0pt\relax}
\providecommand{\BIBentryALTinterwordstretchfactor}{4}
\providecommand{\BIBentryALTinterwordspacing}{\spaceskip=\fontdimen2\font plus
\BIBentryALTinterwordstretchfactor\fontdimen3\font minus
  \fontdimen4\font\relax}
\providecommand{\BIBforeignlanguage}[2]{{%
\expandafter\ifx\csname l@#1\endcsname\relax
\typeout{** WARNING: IEEEtran.bst: No hyphenation pattern has been}%
\typeout{** loaded for the language `#1'. Using the pattern for}%
\typeout{** the default language instead.}%
\else
\language=\csname l@#1\endcsname
\fi
#2}}
\providecommand{\BIBdecl}{\relax}
\BIBdecl

\bibitem{Karlsson09}
M.~Karlsson and E.~Agrell, ``Which is the most power-efficient modulation
  format in optical links?'' \emph{Opt. Express}, vol.~17, no.~13, pp.
  10\,814--10\,819, Jun 2009.

\bibitem{DiRosa25}
G.~Di~Rosa, O.~Jovanovic, M.~Kuipers, and J.-P. Elbers, ``Demonstration of
  low-complexity triple-rate coherent {PON} achieving up to 200 {Gbit}/s
  symmetric data rates,'' in \emph{Proc. European Conf. on Opt. Commun.
  (ECOC)}, Copenhagen, Denmark, 2025.

\bibitem{Renaudier2012}
J.~Renaudier \emph{et~al.}, ``Generation and detection of 28 {Gbaud}
  polarization switched-{QPSK} in {WDM} long-haul transmission systems,''
  \emph{J. Lightwave Technol.}, vol.~30, no.~9, pp. 1312--1318, May 2012.

\bibitem{pon_ldpc}
D.~Zhang, D.~Liu, X.~Wu, and D.~Nesset, ``Progress of {ITU-T} higher speed
  passive optical network ({50G-PON}) standardization,'' \emph{J. Optical
  Commun. and Netw.}, vol.~12, no.~10, pp. D99--D108, 2020.

\bibitem{burg_vlsi_tradeoffs}
C.~Roth, A.~Cevrero, C.~Studer, Y.~Leblebici, and A.~Burg, ``Area, throughput,
  and energy-efficiency trade-offs in the {VLSI} implementation of {LDPC}
  decoders,'' in \emph{Proc. {IEEE} Int. Symp. of Circuits and Syst. (ISCAS)},
  Rio de Janeiro, Brazil, 2011, pp. 1772--1775.

\bibitem{1363033}
D.~Hocevar, ``A reduced complexity decoder architecture via layered decoding of
  {LDPC} codes,'' in \emph{Proc. IEEE Workshop on Signal Proc. Systems (SIPS)},
  Austin, Texas, USA, 2004, pp. 107--112.

\bibitem{5960770}
A.~Leven, F.~Vacondio, L.~Schmalen, S.~ten Brink, and W.~Idler, ``Estimation of
  soft {FEC} performance in optical transmission experiments,'' \emph{IEEE
  Photon. Technol. Lett.}, vol.~23, no.~20, pp. 1547--1549, 2011.

\end{thebibliography}

\end{document}